\documentclass{jfm}

\renewcommand{\absfooterflag}{}
\renewcommand{\pagelimitfooter}{}

\usepackage{graphicx}
\usepackage{multirow}
\usepackage{newtxtext}
\usepackage{newtxmath}
\usepackage{natbib}
\usepackage{etoolbox}
\makeatletter
\let\@j@urnal\@empty
\patchcmd{\ps@titlepage}
  {\hbox to \textwidth{{\fboxsep0pt\fbox{\parbox{\textwidth}{\par\vskip2.7pc\centerline{Banner appropriate to article type will appear here in typeset article}\par\vskip2.7pc}}}}}
  {}{}{\PackageError{jfm-banner}{Cannot hide the title-page banner}%
    {Check the banner definition in jfm.cls.}}
\patchcmd{\@maketitle}{\addvspace{5pc}}{}
  {}{\PackageError{jfm-banner}{Cannot remove the banner space}%
    {Check the title definition in jfm.cls.}}
\patchcmd{\@maketitle}
  {(Received xx; revised xx; accepted xx)\hfill}
  {}{}{\PackageError{jfm-history}{Cannot remove the title-page history placeholder}
    {Check the title definition in jfm.cls.}}
\makeatother
\usepackage{hyperref}
\usepackage{caption}
\hypersetup{
    colorlinks=true,
    citecolor=blue,
    linkcolor=blue,
    urlcolor=blue,
}
\makeatletter
\patchcmd{\NAT@citex}
  {\@citea\NAT@hyper@{\NAT@nmfmt{\NAT@nm}%
    \hyper@natlinkbreak{\NAT@aysep\NAT@spacechar}{\@citeb\@extra@b@citeb}%
    \NAT@date}}
  {\@citea\NAT@nmfmt{\NAT@nm}\NAT@aysep\NAT@spacechar
    \NAT@hyper@{\NAT@date}}
  {}{\PackageError{jfm-link-style}{Cannot format parenthetical citation links}%
    {Check the installed natbib version.}}
\patchcmd{\NAT@citex}
  {\@citea\NAT@hyper@{\NAT@nmfmt{\NAT@nm}%
    \hyper@natlinkbreak{\NAT@spacechar\NAT@@open\if*#1*\else#1\NAT@spacechar\fi}%
      {\@citeb\@extra@b@citeb}%
    \NAT@date}}
  {\@citea\NAT@nmfmt{\NAT@nm}%
    \NAT@spacechar\NAT@@open\if*#1*\else#1\NAT@spacechar\fi
    \NAT@hyper@{\NAT@date}}
  {}{\PackageError{jfm-link-style}{Cannot format textual citation links}%
    {Check the installed natbib version.}}
\makeatother
\DeclareRobustCommand{\figref}[2][figure]{\hyperref[#2]{#1~\ref*{#2}}}

\title{On the bi-stable wake transitions of a rectangular base body}
\author{Chao Xia\aff{1},
Guglielmo Minelli\aff{1,3},
Yajun Fan\aff{2,4}
\corresp{\email{Yajun.Fan@oist.jp}},
Simone Sebben\aff{1}
 \and Olivier Cadot\aff{2}}

\affiliation{\aff{1}Department of Mechanical Engineering, Chalmers University of Technology, Gothenburg 412 96, Sweden
\aff{2}School of Engineering, University of Liverpool, Liverpool L69 3GH, UK
\aff{3} Department of Industrial Engineering / CIRI Aerospace, University of Bologna, 47121 Forlì, Italy
\aff{4} Fluid Mechanics Unit, Okinawa Institute of Science and Technology, Okinawa 904-0495, Japan}

\begin{document}

\maketitle

\begin{abstract}
Wall-resolved large-eddy simulations are performed for a taller-than-wide square-back Ahmed body ($Re=2.1\times10^{5}$) at variable attitudes of pitch and yaw. The aim is to identify the conditions that give rise to bi-stable wake dynamics, characterised by random switching between two equilibrium states. Denoted P and N, these states correspond to positive and negative vertical components of the base pressure gradient, respectively. Four configurations combine a moving or static ground with the presence or absence of underbody supports. It is found that any element that reduces the underbody flow momentum, such as support wakes and the boundary layer that develops on the static ground, favours the P state, whereas the flat streamlines imposed by the moving ground promote the N state. The presence of the supports appears to be a necessary condition to trigger the bi-stable dynamics at yaw whether the ground is moving or static. A bifurcation framework with turbulent background is thus proposed to describe this phenomenon.
\end{abstract}

\section{Introduction}
The wake behind a bluff body with a rectangular base undergoes a symmetry-breaking pitchfork bifurcation as the Reynolds number increases, giving rise to two steady states with opposite wake asymmetries. \citet{Zampogna_2023} showed that this asymmetry aligns with the major axis of the rectangular base and emerges at \(Re\approx300\), depending on geometric details. At higher Reynolds numbers, the asymmetric states persist, and the wake switches between them, producing substantial unsteady aerodynamic effects on the body. 

Apart from the study of \cite{Zampogna_2023} and \cite{Legeai_2020} in the turbulence regime, all investigations consider the body in proximity to a wall with or without underbody supports to mimic ground vehicles. A pitchfork bifurcation also occurs at a similar Reynolds number for a wider-than-tall body above a static ground, producing horizontal wake asymmetry \citep{Grandemange_2012-PRE, Evstafyeva_2017-JFM}. At Reynolds numbers representative of real vehicles, \citet{Grandemange_2015-JWEIA} reported bi-stable horizontal wake switching for a body equipped with four rotating wheels above a moving ground to reproduce real road conditions. However, there have been no reports of horizontal bistability with real cars tested so far, but often of vertical bistability \citep{Cadot_2026_IJHFF} obtained by changing the car attitude (pitch, yaw and clearance). These observations motivate fundamental investigations of taller-than-wide square-back bodies, whose bifurcated states exhibit vertical asymmetry.

The conditions for bistability as the attitude varies are non-trivial for the present configuration with a ground and supports. For wider-than-tall bodies, bistability occurs when the attitude preserves horizontal reflectional symmetry, whereas no corresponding symmetry exists in the vertical direction. The laminar pitchfork bifurcation of a taller-than-wide body with a ground and supports has not yet been reported. At higher Reynolds numbers, however, vertical bistability has been documented for supported bodies above a static ground \citep{Grandemange_2013-PoF, Schmidt_2018, Castelain_2018,Bonnavion_2018_JFM}. In particular, \cite{Fan_JFM_2022, Fan_JFM_2025} examined the bi-stable transitions and wake topology across the attitude parameter space. They identified three conditions for bistability: with slight nose-down pitch at zero yaw, with yaw at small nose-up pitch, and with yaw at large nose-up pitch associated with ground separation.

Against this background, the present study examines how underbody supports and ground motion affect the three conditions for vertical bistability identified above. We use wall-resolved large-eddy simulations (WRLES) of a rectangular base body to compare configurations with and without supports under both static and moving ground conditions. Predicting bi-stable transitions is of major interest due to the large scale unsteady aerodynamic phenomena associated with them. The study is therefore relevant to the aerodynamics of ground vehicles or flying objects operating close to a surface.
The remainder of the paper is organized as follows. Section~\ref{sec:method} describes the geometry and the numerical setup. Section~\ref{sec:results} presents the conditions under which bistability occurs as pitch and yaw are varied across the four ground and support configurations. Section~\ref{sec:Discussion} discusses the effects of moving ground and the existence of bistability at yaw. Section~\ref{sec:conclusion} concludes the paper.

\vspace{-6pt}
\section{Geometry and Numerical setup}
\label{sec:method}
\begin{figure}
\centering
 \includegraphics[width=1\textwidth]{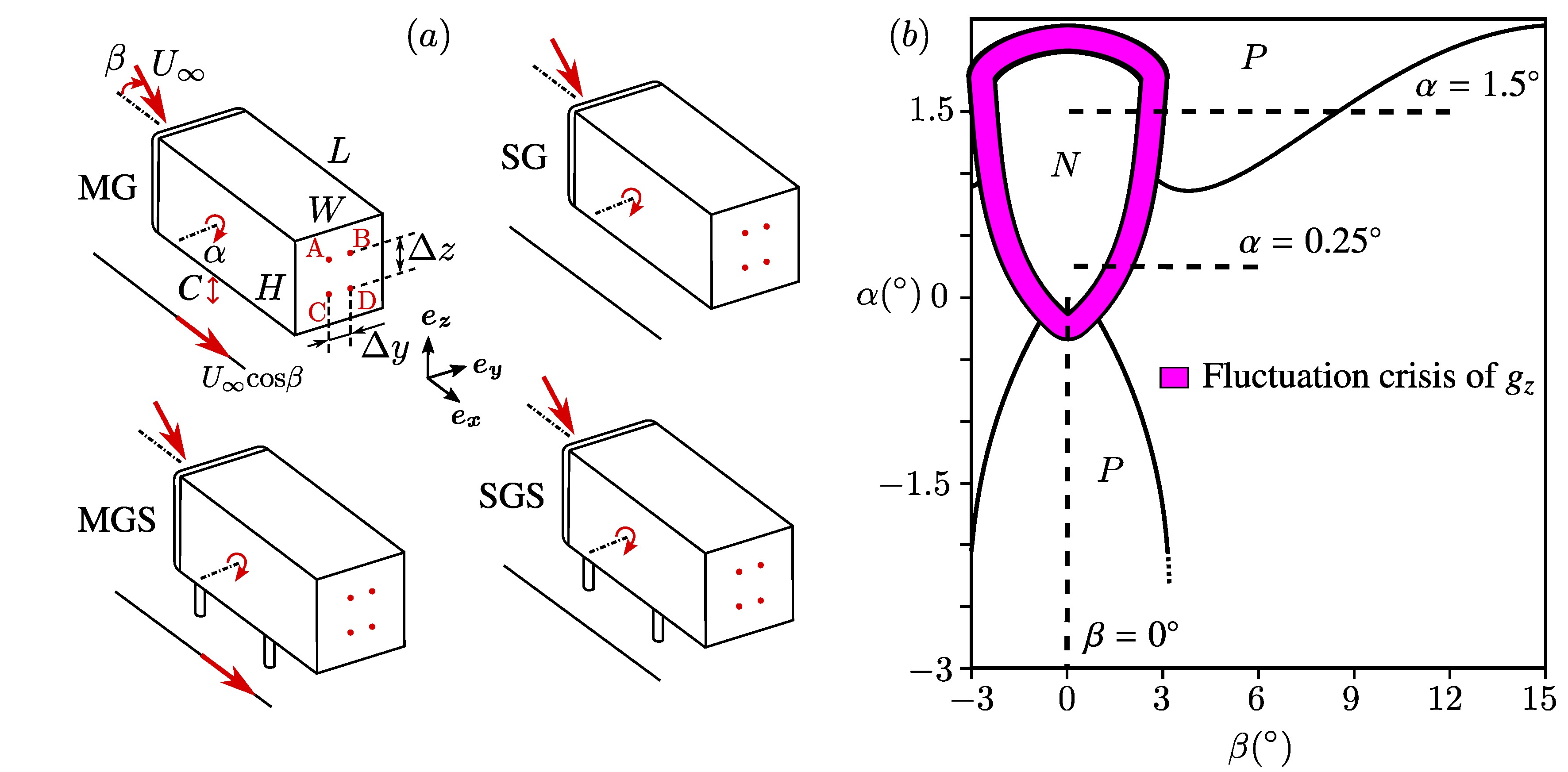}
  \caption{Model geometry. ($a$) Body at pitch $\alpha$ and yaw $\beta$ for the MG, SG, MGS and SGS configurations. ($b$) Three investigated paths ($\beta=0^\circ$, $\alpha=0.25^\circ$ and $\alpha=1.5^\circ$) superimposed on the experimental SGS transition diagram reported by \citet{Fan_JFM_2022}.}
\label{fig:geo}
\vspace{-6pt}
\end{figure}

The rectangular body in \figref{fig:geo}($a$) is a taller-than-wide square-back Ahmed model with dimensions $L=560$~mm, $W=180$~mm and $H=200$~mm.
The ground clearance is fixed at $C=20$~mm, measured midway between the front and rear axles.
The ground is either moving (MG) or static (SG), and the body is studied with or without four cylindrical supports of diameter 15~mm.
This gives four configurations, denoted MG and SG without supports, and MGS and SGS with supports.
The body attitude is defined by the pitch angle $\alpha$ and yaw angle $\beta$ shown in \figref{fig:geo}($a$).
The free-stream velocity is $U_\infty=16$~m s$^{-1}$, giving $Re=U_\infty H/\nu=2.1\times10^{5}$, where $\nu$ is the kinematic viscosity of air.

Following \citet{Fan_JFM_2022}, we characterise the wake states using dimensionless base pressure gradients.
The vertical and horizontal components are derived from pressure coefficients at four base locations A--D (\figref{fig:geo}($a$)):
$$g_z=H\frac{(c_{p\text{A}}+c_{p\text{B}})-(c_{p\text{C}}+c_{p\text{D}})}{2\Delta z},\qquad g_y=H\frac{(c_{p\text{B}}+c_{p\text{D}})-(c_{p\text{A}}+c_{p\text{C}})}{2\Delta y},$$
where $c_p=2(p-p_\infty)/(\rho U_\infty^2)$ is the pressure coefficient, $\rho$ is the air density and $p_\infty$ is the free-stream pressure; $\Delta z=0.45H$ and $\Delta y=0.27H$.
The P and N states have predominantly mean base pressure gradients with positive and negative $z$-components, respectively.
The root-mean-square fluctuation of the vertical gradient $g_{z\text{,rms}}$ is defined through $g_{z\text{,rms}}^2=\overline{g_z^2}-\overline{g_z}^{\,2}$. Here and throughout the paper, an overbar denotes time averaging.
In the SGS configuration, bi-stable switching between these states produces pronounced peaks in $g_{z\text{,rms}}$, each corresponding to a fluctuation crisis \citep{Fan_JFM_2022,Fan_JFM_2025}. These crises are localised in the magenta transition region of the SGS experimental diagram of \citet{Fan_JFM_2022}, reproduced in \figref{fig:geo}($b$).
Guided by this diagram, we examine three paths through the attitude parameter space: $\beta=0^\circ$, $\alpha=0.25^\circ$ and $\alpha=1.5^\circ$.
These paths intersect the SGS fluctuation crisis and are examined for all four configurations.
To limit computational cost, WRLES uses coarser initial sampling followed by local refinement near possible wake transitions.
At $\beta=0^\circ$, $\alpha$ is initially sampled at $0.5^\circ$ intervals from $0^\circ$ to $-2^\circ$ for SGS and MGS, and to $-3^\circ$ for SG and MG.
Near pitch-induced transitions, smaller increments of $0.25^\circ$, $0.15^\circ$, $0.125^\circ$ or $0.075^\circ$ are used.
At $\alpha=0.25^\circ$, $\beta$ is varied from $0^\circ$ to $6^\circ$, typically in increments of $0.5^\circ$ or $1^\circ$.
At $\alpha=1.5^\circ$, the yaw range extends from $0^\circ$ to $12^\circ$, typically in increments of $1^\circ$ or $2^\circ$.
For both yaw paths, increments of $0.5^\circ$ or $0.25^\circ$ are used near possible transitions to better locate the corresponding body attitudes.
In total, approximately 100 computational cases were considered.

The numerical setup follows \citet{Fan_JFM_2025}, with the ground and support configurations varied as described above.
The computational domain has a cross-section of $20H\times10H$ and extends $10H$ upstream and $30H$ downstream of the body, giving a nominal blockage ratio of 0.45\%.
A uniform velocity is prescribed at the inlet, and a pressure boundary condition is applied at the outlet.
No-slip conditions are imposed on the body and static ground, with slip conditions on the top and side boundaries.
For yawed cases, the windward and leeward side boundaries are instead treated as a velocity inlet and a pressure outlet, respectively.
For moving-ground configurations, the ground is modelled as a wall moving at $U_\infty\cos\beta$, consistent with crosswind simulations in vehicle aerodynamics \citep{brandt2022base}.
The simulations are performed using the finite-volume solver ELEMENTS-v4.1.1 \citep{ELEMENTSV4.1.12023}, which is based on OpenFOAM.
Subgrid-scale turbulence is modelled using the wall-adapting local eddy-viscosity (WALE) model \citep{nicoud1999subgrid}.
The mesh contains approximately $6.0\times10^7$ cells and follows the medium mesh strategy of \citet{Fan_JFM_2025}.
The mean $y^+$ is approximately 0.4, with time-averaged values below unity over most of the body surface.
Details of the mesh generation and sensitivity analysis, together with experimental validation of the wake structure and the force and base-suction coefficients at several body attitudes, are reported by \citet{Fan_JFM_2025}.

A time step of $0.004 H/U_\infty$ keeps the Courant-Friedrichs-Lewy (CFL) number close to unity in more than 95\% of the domain.
All simulations are initialised from a quiescent state and run for an initial transient of $200H/U_\infty$ before statistical sampling.
Both time-averaged and instantaneous flow quantities are then monitored throughout the sampling period.
For all three paths, cases in and around the fluctuation crisis region of \figref{fig:geo}($b$) are sampled for a further $2200H/U_\infty$.
This longer sampling period is used to capture long-period bi-stable switching.
All other cases are sampled for a further $600H/U_\infty$.
The computational cost is approximately 85{,}000 CPUh per attitude, rising to 255{,}000 CPUh for cases requiring the longer sampling period.

\section{Results}\label{sec:results}
In the following, the velocity components are normalised by $U_\infty$, such that $(u_x^*,u_y^*,u_z^*)=(u_x,u_y,u_z)/U_\infty$, and the streamwise wall shear stress is defined as $\tau_x^*=\tau_x/(\rho U_\infty^2)$.

\subsection{The pitch transition}
\begin{figure}
\centerline{\includegraphics[width=1\textwidth]{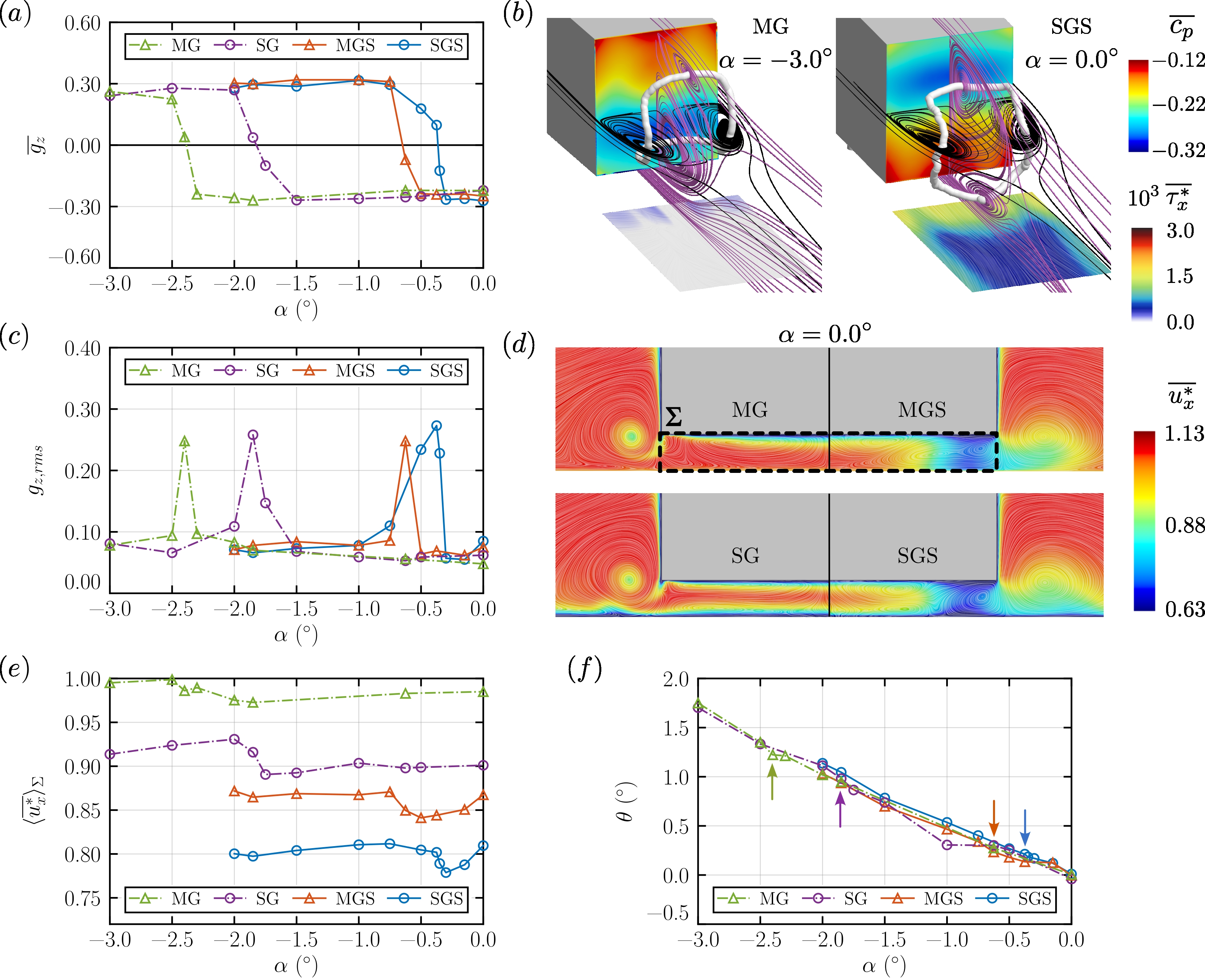}}
\caption{Transition with pitch $\alpha$ at $\beta = 0^\circ$ for the MG, SG, MGS and SGS configurations (see \figref{fig:geo}). ($a$): Mean vertical pressure gradient component $\overline{g_z}(\alpha)$. ($b$): Mean recirculating flow structure of the P state (MG, $\alpha=-3^\circ$, left) and N state (SGS, $\alpha=0^\circ$, right). ($c$): Fluctuation of the vertical pressure gradient component $g_{z\text{,rms}}$. ($d$): Mean streamwise velocity component $\overline{u_x^*}$ in the plane of the base at $\alpha=0^\circ$. Only half of the symmetric flow field is shown for each configuration. ($e$): Characteristic underbody velocity $\langle \overline{u_x^*}\rangle_\Sigma$. ($f$): Characteristic underbody flow angle $\theta=\tan^{-1}[{\langle \overline{u_z^*}\rangle_\Sigma}/{\langle \overline{u_x^*}\rangle_\Sigma}]$. In $(e,f)$, the velocity components are area-averaged over the pitch-dependent rear underbody region $\Sigma$. Vertical arrows matching the curve colours in ($f$) mark the transition pitch angles determined from the maxima of $g_{z\text{,rms}}$ in ($c$).}
\label{fig:pitch}
\end{figure}
The yaw is set to zero and the pitch is varied between $-3^\circ$ and $0^\circ$ corresponding to nose-down attitudes. In the absence of both the ground and supports, the geometry would satisfy the reflectional symmetry $\alpha \xrightarrow{} -\alpha$. The P and N states would then be expected at nose-down and nose-up attitudes, respectively, with a bi-stable transition at $\alpha_T=0^\circ$. This configuration, which is not investigated in the present study, will be referred to as the free configuration.

\figref[Figure]{fig:pitch}($a$) shows the P and N states at $\overline{g_z}\approx+0.3$ and $\overline{g_z}\approx-0.3$, respectively, for all four configurations. Representative examples are presented in \figref{fig:pitch}($b$) for MG at $\alpha=-3^\circ$ (P state, left) and SGS at $\alpha=0^\circ$ (N state, right). Their mean recirculating flow structures are illustrated using streamlines, the identified recirculating torus and the base pressure coefficient distributions. For a given state (P or N), these structures are very similar across the four configurations.
As expected from the absence of a boundary layer for the MG case, an almost zero shear stress is found in \figref{fig:pitch}($b$, left).

The bi-stable wake transitions are identified by peaks in \(g_{z\text{,rms}}\) approaching 0.3 in \figref{fig:pitch}($c$). Each peak marks a fluctuation crisis and coincides with a switch in the mean wake state in \figref{fig:pitch}($a$). Transitions are thus observed at $\alpha_T=-2.40^\circ, -1.85^\circ, -0.63^\circ, -0.38^\circ$ for MG, SG, MGS and SGS, respectively. These angles are identified from the $g_{z\text{,rms}}$ maxima and confirmed by the corresponding $g_z$ time series (not shown for brevity), which display characteristic bi-stable switching between the P and N states \citep{Fan_JFM_2022}. Relative to the free configuration, for which $\alpha_T=0^\circ$, MG retains the N state down to $\alpha_T=-2.40^\circ$. Replacing the moving ground with a static ground shifts the transition angle by only $+0.55^\circ$, to $-1.85^\circ$ for SG. Adding supports produces larger positive shifts of $+1.77^\circ$ for MGS relative to MG and $+1.47^\circ$ for SGS relative to SG. Thus, the moving ground favours the N state, whereas support wakes and, more weakly, the static-ground boundary layer favour the P state. For SGS, the simulated transition occurs at $\alpha_T=-0.38^\circ$, compared with the experimental value of $-0.15^\circ$ reported by \citet{Fan_JFM_2022}. It likely reflects competition between ground proximity, which promotes N, and the support wakes and static ground boundary layer, which promote P. The role of the underbody flow in these configuration dependent transitions is examined next.

\figref[Figure]{fig:pitch}($d,e$) characterises the mean underbody flow for the four configurations. \figref[Figure]{fig:pitch}($d$) shows the spatial distribution of the mean streamwise velocity $\overline{u_x^*}(y,z)$ in the base plane at $\alpha=\beta=0^\circ$. We define the characteristic underbody velocity $\langle \overline{u_x^*}\rangle_\Sigma$ as the area average of $\overline{u_x^*}$ over a rectangular region $\Sigma$. This region spans the body width ($W$) and extends from the ground to the lower edge of the base. Its vertical extent is the pitch-dependent rear clearance $C_r(\alpha)$. The dashed rectangle in figure~\ref{fig:pitch}($d$) outlines $\Sigma$ at $\alpha=0^\circ$. \figref[Figure]{fig:pitch}($e$) shows how this quantity varies with the pitch angle $\alpha$. At $\alpha=0^\circ$, MG exhibits the highest and most spatially uniform underbody velocity, with $\langle \overline{u_x^*}\rangle_\Sigma$ close to unity. The ground boundary layer in SG lowers this value to approximately 0.9. Support wakes create distinct low-speed regions in \figref{fig:pitch}($d$) and further reduce the characteristic velocity to approximately 0.85 for MGS and 0.8 for SGS. \citet{Su_2023_PoF} similarly reported a reduction in normalised underbody velocity after adding wheels to a square-back Windsor body.

At comparable pitch angles, the characteristic underbody velocity $\langle \overline{u_x^*}\rangle_\Sigma$ decreases in the order MG, SG, MGS and SGS in \figref{fig:pitch}($e$). Within each configuration, this velocity varies only weakly with $\alpha$, apart from abrupt reductions coincident with state transitions. The characteristic underbody flow angle is defined as $\theta=\tan^{-1}[{\langle \overline{u_z^*}\rangle_\Sigma}/{\langle \overline{u_x^*}\rangle_\Sigma}]$. By contrast, $\theta$ varies approximately linearly with $\alpha$ and follows a similar trend for all four configurations in \figref{fig:pitch}($f$). The arrows matching the curve colours in \figref{fig:pitch}($f$) locate the transition pitch angles identified from the maxima of $g_{z\text{,rms}}$ in \figref{fig:pitch}($c$). Pitch therefore changes primarily the characteristic underbody flow angle, rather than the characteristic underbody velocity, within each configuration. Configurations with higher values of $\langle \overline{u_x^*}\rangle_\Sigma$ exhibit transitions at more negative pitch angles.

\begin{figure}
\centerline{\includegraphics[width=1\textwidth]{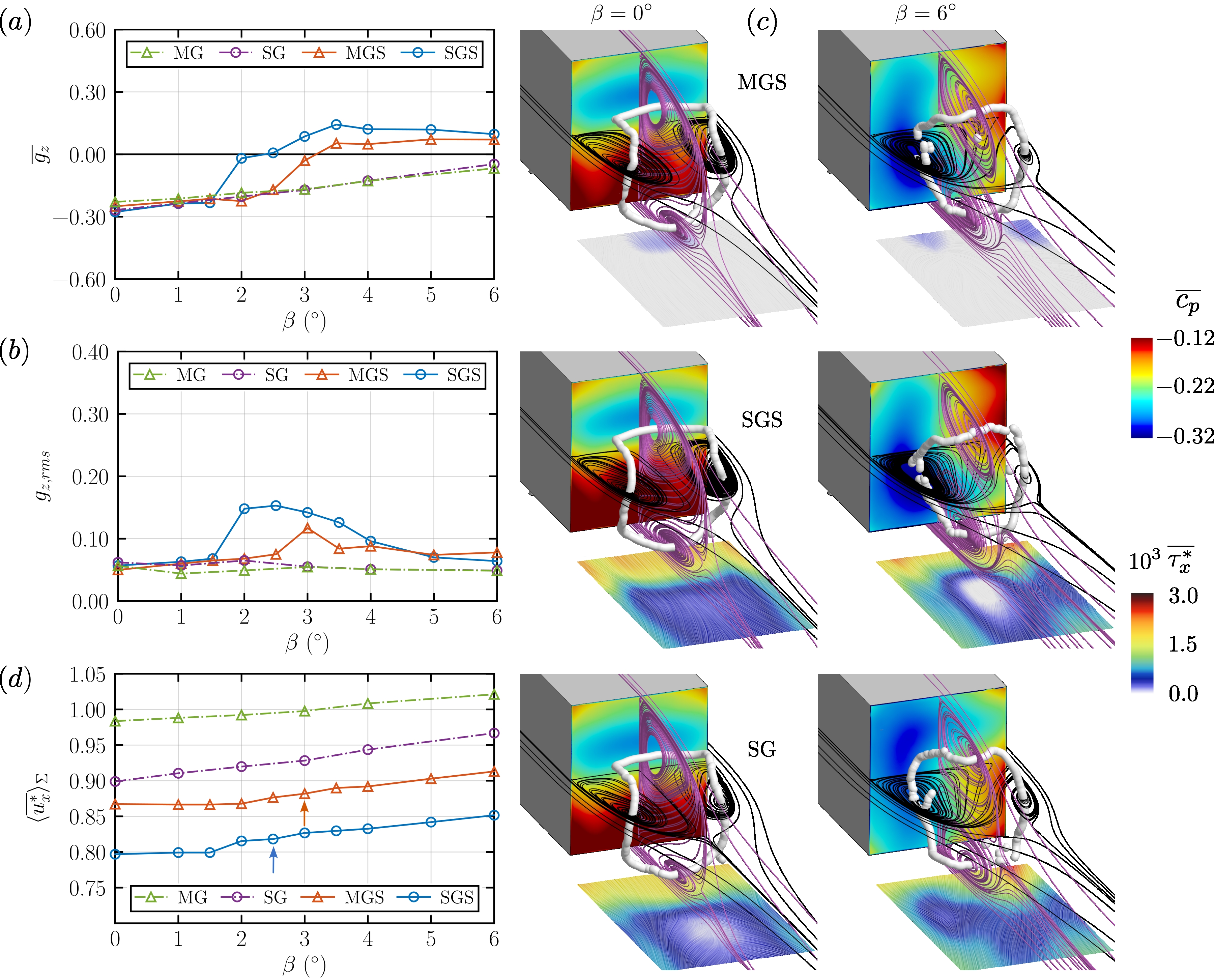}}
\caption{Transition with yaw $\beta$ at $\alpha=0.25^\circ$ for the MG, SG, MGS and SGS configurations (see \figref{fig:geo}). MG results are included in panels ($a$), ($b$) and ($d$) only. ($a$): Mean vertical pressure gradient component $\overline{g_z}(\beta)$. ($b$): Fluctuation of the vertical pressure gradient component $g_{z\text{,rms}}$. ($c$): Mean recirculating flow structure at $\beta=0^\circ$ (left) and $\beta=6^\circ$ (right) for MGS (top), SGS (middle) and SG (bottom). ($d$): Characteristic underbody velocity $\langle \overline{u_x^*}\rangle_\Sigma$ (as defined in \figref{fig:pitch}($d$)). Vertical arrows matching the curve colours in ($d$) mark the yaw angles of the $g_{z\text{,rms}}$ maxima in ($b$).}
\label{fig:yaw1}
\end{figure}
\begin{bottomfigure}
\centerline{\includegraphics[width=1\textwidth]{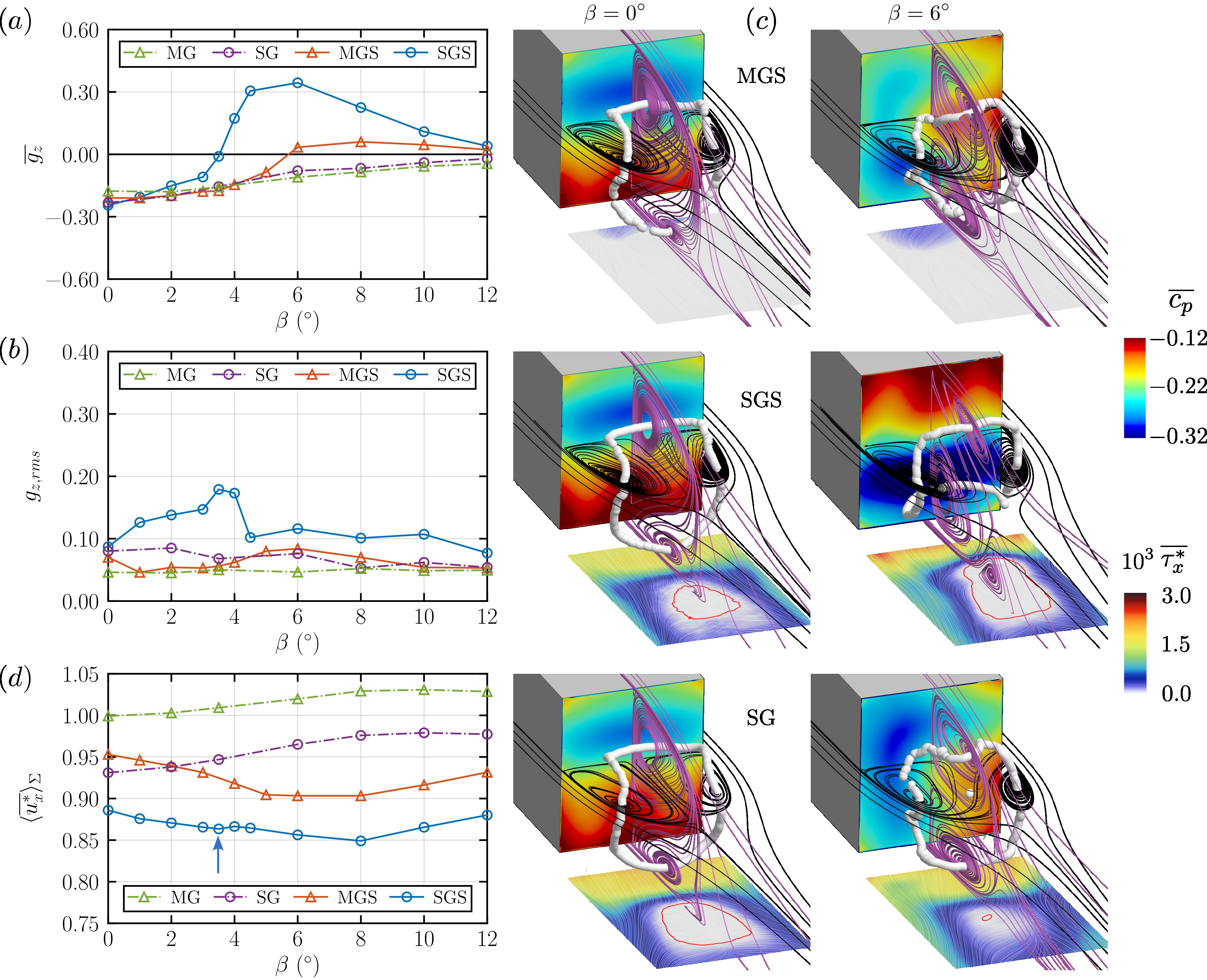}}
\caption{Transition with yaw $\beta$ at $\alpha=1.5^\circ$ for the MG, SG, MGS and SGS configurations (see \figref{fig:geo}). MG results are included in panels ($a$), ($b$) and ($d$) only. ($a$): Mean vertical pressure gradient component $\overline{g_z}(\beta)$. ($b$): Fluctuation of the vertical pressure gradient component $g_{z\text{,rms}}$. ($c$): Mean recirculating flow structure at $\beta=0^\circ$ (left) and $\beta=6^\circ$ (right) for MGS (top), SGS (middle) and SG (bottom). The red contours ($\overline{\tau_x^*}=0$) delimit ground-separation regions where $\overline{\tau_x^*}<0$. ($d$): Characteristic underbody velocity $\langle \overline{u_x^*}\rangle_\Sigma$ (as defined in \figref{fig:pitch}($d$)). The blue vertical arrow in ($d$) marks the yaw angle of the SGS fluctuation crisis, identified by the maximum of $g_{z\text{,rms}}$ in ($b$).}
\label{fig:yaw2}
\end{bottomfigure}
\subsection{The yaw transitions}

For the first yaw transition, the pitch angle is set to a small nose-up attitude $\alpha = 0.25^\circ$ and the yaw is varied between $0^\circ$ and $6^\circ$ as depicted by the corresponding path in \figref{fig:geo}($b$). Although all four configurations exhibit comparable N states at $\beta=0^\circ$, the yaw sweep leads to two distinct scenarios. For the supported conditions (SGS and MGS), the mean vertical gradient changes sign between $\beta=0^\circ$ and $6^\circ$ in \figref{fig:yaw1}($a$). This sign change occurs through a fluctuation crisis, for which $g_{z\text{,rms}}$ exceeds 0.1 in \figref{fig:yaw1}($b$). By contrast, the unsupported conditions (MG and SG) show neither a sign change nor a fluctuation crisis, and the mean vertical gradient remains negative throughout. At $\beta=6^\circ$ in \figref{fig:yaw1}($c$, right), both the MGS and SGS pressure distributions at the base appear symmetric by vertical reflection of the SG case due to their opposite sign of the vertical gradient component. For MGS and SGS, the mean base pressure gradient has rotated by yawing the body encompassing a fluctuation crisis of the vertical component within the attitude range $2^\circ$ to $4^\circ$ in agreement with the SGS experiment of \cite{Fan_JFM_2022}, while it has continuously rotated for the SG and MG conditions without any fluctuating behaviour. \figref[Figure]{fig:yaw1}($d$) shows the evolution of the characteristic underbody velocity $\langle \overline{u_x^*}\rangle_\Sigma$ with yaw. The differences among the configurations at $\beta=0^\circ$ persist as yaw increases. The arrows matching the curve colours in \figref{fig:yaw1}($d$) locate the $g_{z\text{,rms}}$ maxima in \figref{fig:yaw1}($b$). The crisis occurs at a larger yaw angle for MGS than for SGS, consistent with the higher characteristic underbody velocity of MGS. The absence of a fluctuation crisis in MG and SG is associated with their higher characteristic underbody velocity and highlights the importance of support wakes for bistability at yaw.

For the second yaw transition, the pitch angle is set to a larger nose-up attitude of $\alpha = 1.5^\circ$ and the yaw is varied between $0^\circ$ and $12^\circ$ as depicted by the corresponding path in \figref{fig:geo}($b$). \figref[Figure]{fig:yaw2}($a,b$) shows that only the SGS configuration undergoes a sign change accompanied by a fluctuation crisis. The blue arrow in \figref{fig:yaw2}($d$) marks the yaw angle of the corresponding $g_{z\text{,rms}}$ maximum in \figref{fig:yaw2}($b$). Looking at $\beta=6^\circ$, corresponding to the switched recirculating flow structure in \figref{fig:yaw2}($c$), we see a clear ground separation associated with this P state of the wake, highlighted by the red contour for SGS (middle right). This observation corroborates the experiment of \cite{Fan_JFM_2025} with SGS conditions,  which showed that N to P transitions at high positive pitch are associated with ground boundary layer separation induced by the adverse pressure gradient beneath the recirculating bubble closure. Under MGS conditions, the moving ground suppresses this boundary layer, as indicated by the near-zero wall shear stress in \figref{fig:yaw2}($c$, top). This suppression prevents the ground-separation-driven transition to a pronounced P state. The mean vertical pressure gradient component under MGS nevertheless changes sign in \figref{fig:yaw2}($a$), but remains close to zero and exhibits no fluctuation crisis in \figref{fig:yaw2}($b$). By contrast, in the unsupported MG and SG configurations, the mean gradient remains negative and no fluctuation crisis occurs, as shown in \figref{fig:yaw2}($a,b$). Within the configurations considered, a ground boundary layer therefore appears necessary but not sufficient for a sustained N to P transition. The associated separation region must also be sufficiently large. Indeed, at $\beta=6^\circ$, the ground separation region under SG is much smaller than that under SGS, as indicated by the red contour in \figref{fig:yaw2}($c$, bottom right). The characteristic underbody velocity $\langle \overline{u_x^*}\rangle_\Sigma$ under SG remains close to 0.95 in \figref{fig:yaw2}($d$), suggesting that the flow retains sufficient momentum to limit separation. The separated region therefore remains too small to force the state transition.
\section{Discussion} \label{sec:Discussion}

\subsection{Moving ground vs. static ground}
Different wake states are observed depending on the ground condition. At a given support condition, a moving ground retains the N state to more negative pitch angles than a static ground (MG versus SG and MGS versus SGS, \figref{fig:pitch}$a$). For the supported configurations, the N state also persists to a larger yaw angle under MGS conditions when compared with SGS conditions (\figref{fig:yaw1}$a$). Thus, a moving ground tends to select the N state, whereas a static ground favours the P state. This preference may reflect the vertical displacement of the streamlines caused by boundary layer growth over a static ground, compared with the flatter streamlines imposed by a moving ground. The corresponding wake state changes can modify the aerodynamic loads. For the same geometry under the SGS condition, \citet{Fan_JFM_2022} reported variations of $\pm 0.02$ in lift or side force coefficients and changes of up to 5\% in drag.

The transition to a pronounced P state at high pitch ($\alpha>1^\circ$ in \figref{fig:geo}$b$) is associated with ground separation under the SGS condition. This transition induced by the ground separation is suppressed by the moving ground (see SGS vs. MGS in \figref{fig:yaw2}). As shown by \cite{Fan_JFM_2022}, low clearance represents a condition similar to high positive pitch and can likewise trigger a ground separation induced transition.

The presence of supports also appears critical because these large obstructions reduce the characteristic underbody velocity $\langle \overline{u_x^*}\rangle_\Sigma$ at all attitudes (see for a given ground condition \figref[figures]{fig:pitch}$e$,~\ref{fig:yaw1}$d$,~\ref{fig:yaw2}$d$). This lower velocity is favourable to the P state for both moving and static ground in \figref{fig:pitch}$a$. It also appears to be a necessary condition for a fluctuation crisis at yaw (see \figref{fig:yaw1}$a,b$), as removing the supports suppresses this transition. Consistently, \cite{DallaLonga_2019} observed vertical bistability for a simplified lorry geometry ($H/W=1.16$) without supports at a much larger ground clearance ($C/H=0.59$), whereas in our previous work with supports, it occurred at a considerably smaller ground clearance ($C/H\approx0.16$) \citep{Fan_JFM_2022}, further indicating that the supports favour the P state.  The following discussion is an attempt to understand the bi-stable condition at yaw.

\begin{figure}
\centerline{\includegraphics[width=1.0\textwidth]{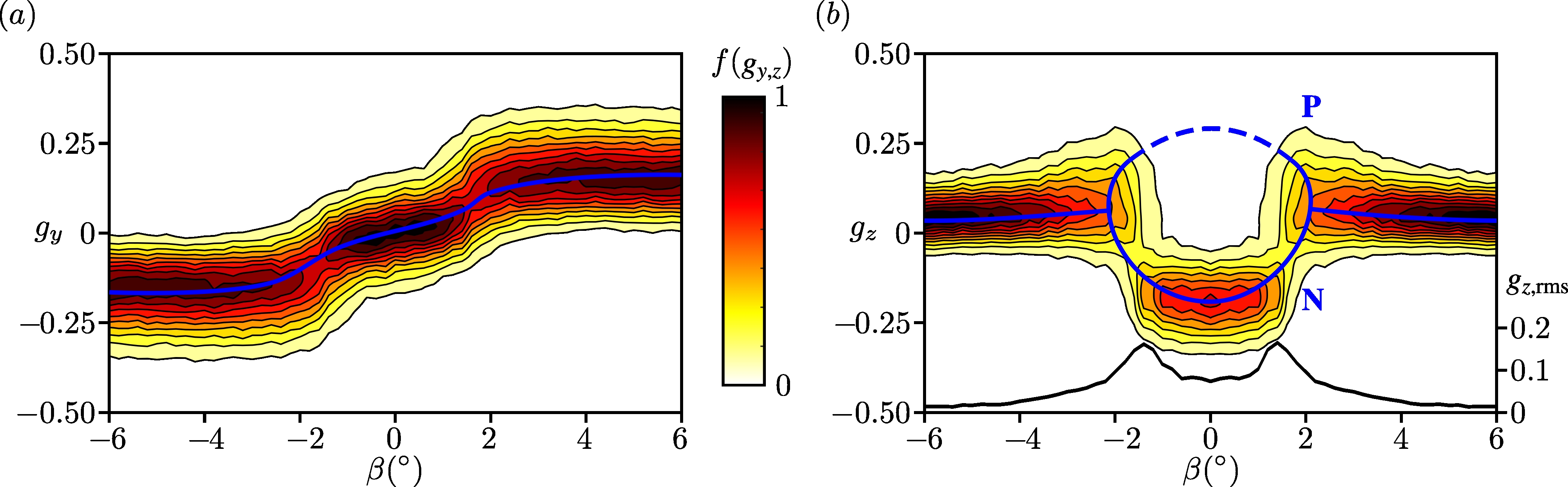}}
\caption{
Experimental probability density functions of the base pressure gradient components during a yaw sweep at $\alpha=0.25^\circ$: ($a$) $f(g_y)$ and ($b$) $f(g_z)$ and $g_{z\text{,rms}}$. Data are from \citet{Fan_PhD}. In ($b$), the blue curves schematically represent the P and N equilibrium branches of the proposed imperfect bifurcation controlled by yaw.}
\label{fig:bifurcation}
\end{figure}

\subsection{On the existence of bistability at yaw}
To discuss the existence of bistability at yaw, we consider the experimental probability density functions shown in \figref{fig:bifurcation}, based on data from \citet{Fan_PhD} acquired at yaw increments of $0.05^\circ$. The WRLES with SGS configuration captures the same qualitative transition in \figref{fig:yaw1}($a,b$), although its coarser yaw sampling limits the precision with which the transition angle can be identified. Quantitative differences may also arise from the incoming ground boundary layer and blockage, as discussed by \citet{Fan_JFM_2025}. The most probable value of $g_y$ varies continuously with yaw in \figref{fig:bifurcation}($a$), whereas that of $g_z$ changes discontinuously near $\beta=\pm1.5^\circ$ in \figref{fig:bifurcation}($b$). The schematic blue branches therefore suggest that the vertical wake dynamics can be interpreted as a yaw controlled imperfect bifurcation. Their dashed portions denote proposed branches that are not explored by the wake.
Comparison with \figref{fig:yaw1}($a,b$) suggests that supports make the P branch accessible along the $\alpha=0.25^\circ$ yaw path, although only over a narrow range of yaw angles. Intermittent switching between the accessible P and N branches then gives rise to bistability and the peaks in $g_{z\text{,rms}}$. Conversely, the absence of a fluctuation crisis in the unsupported MG and SG configurations suggests that the wake remains confined to the N branch. Under this interpretation, the base pressure gradient vector would rotate smoothly with yaw without switching between competing branches. A related attitude-controlled bifurcation was reported by \citet{Bonnavion_2018_JFM} for a pitched Ahmed body, where bistability occurred in the horizontal direction. Reflection symmetry in that direction resulted in a perfect bifurcation with comparable exploration of its two symmetric branches. In the present ground bounded configuration, the vertical direction lacks reflection symmetry. The unequal accessibility of the P and N branches is therefore consistent with an imperfect bifurcation.
\section{Conclusion}\label{sec:conclusion}
WRLES is used to examine how a moving ground and underbody supports affect bi-stable wake transitions of a taller-than-wide Ahmed body subjected to the steady instability in the vertical direction. It is found that reductions in the characteristic underbody velocity $\langle \overline{u_x^*}\rangle_\Sigma$, caused either by boundary layer development on the static ground or by support wakes, promote the P state of the steady instability. On the other hand, the moving ground that imposes straight streamlines is more likely to select the N state of the instability. Pitching triggers transitions in all four configurations, with higher underbody velocity corresponding to transitions at more negative pitch angles.

A remarkable result is that the presence of the supports seems to be a necessary condition to trigger a wake transition at yaw whether the ground is moving or static. These findings motivate a framework of imperfect bifurcations (in relation to the absence of symmetry) controlled by the body attitude, in which ground motion and supports govern branch accessibility while turbulent fluctuations drive switching between competing wake states. For applications to industrial vehicle aerodynamics, the present contribution suggests that wheels may play a fundamental role for the observation of bi-stable wake in crosswind conditions. In other words, a flying object above a wall subjected to a vertical steady instability should not present any bi-stable behaviour in crosswind conditions.

\backsection[Acknowledgements]{Computational resources were provided by the National Academic Infrastructure for Supercomputing in Sweden (NAISS), funded by the Swedish Research Council.}

\backsection[Funding]{Y.F. gratefully acknowledges financial support from the China Scholarship Council (CSC no. 202006260028). This work was supported by the Khalifa University of Science and Technology under award no. RIG-2023-024.}

\backsection[Declaration of interests]{The authors report no conflict of interest.}

\bibliographystyle{jfm}
\bibliography{jfm}

\end{document}